\documentclass[conference]{IEEEtran}
\usepackage{url}
\IEEEoverridecommandlockouts
\usepackage{cite}
\usepackage{amsmath,amssymb,amsfonts}

\usepackage{listings}
\lstdefinelanguage{json}{
  basicstyle=\ttfamily\footnotesize,
  showstringspaces=false,
  breaklines=true,
  morestring=[b]",
  morecomment=[l]{//},
  morecomment=[s]{/*}{*/},
  morekeywords={true,false,null}
}
\usepackage{newfloat}
\DeclareFloatingEnvironment[name=Listing]{listing}

\usepackage{algorithmicx}
\usepackage{algpseudocode}
\usepackage{algorithm}
\usepackage{tabularx}
\usepackage{hyperref}

\usepackage{graphicx}
\usepackage{textcomp}
\usepackage{booktabs}
\usepackage{xcolor}
\def\BibTeX{{\rm B\kern-.05em{\sc i\kern-.025em b}\kern-.08em
    T\kern-.1667em\lower.7ex\hbox{E}\kern-.125emX}}
\begin{document}
\bstctlcite{BSTcontrol}

\title{From NoSQL to KnowSQL: Queryable Schema Inference in NoSQL Databases}

\author{\IEEEauthorblockN{Calvin Thomas Dani}
\IEEEauthorblockA{
\textit{Santa Clara University}\\
cdani@scu.edu}
\and
\IEEEauthorblockN{Shiva Jahangiri}
\IEEEauthorblockA{
\textit{Santa Clara University}\\
sjahangiri@scu.edu}
\and
\IEEEauthorblockN{ Thomas H{\"u}tter}
\IEEEauthorblockA{
\textit{Software Competence Center Hagenberg}\\
thomas.huetter@scch.at}
\and
\IEEEauthorblockN{Wail Alkowaileet}
\IEEEauthorblockA{
\textit{King Abdulaziz City for Science and Technology}\\
walkowaileet@kacst.gov.sa}
\and
\IEEEauthorblockN{Michael J. Carey}
\IEEEauthorblockA{
\textit{University of California, Irvine}\\
mjcarey@ics.uci.edu}
}

\maketitle

\begin{abstract}
Semi-structured data (e.g., JSON documents, logs, IoT telemetry, and API outputs) is central to modern analytics, governance, and operational monitoring. Because its structure evolves and varies across sources, NoSQL DBMSs often store it without a dependable schema, complicating exploration, query authoring, validation, and schema-drift detection.

We present four native SQL schema-inference functions implemented inside the database engine. Unlike external, Spark-style pipelines, our functions avoid data export and separate analytics jobs, enabling low-latency, iterative schema-on-read workflows over large collections. They infer schemas from datasets, query results, and internal system structures by leveraging LSM components, existing metadata, and sampling, making schema information directly queryable in the DBMS. Experiments on real-world datasets show at least two orders of magnitude speedup over Spark-based methods.
\end{abstract}


\section{Introduction}
Semi-structured data is increasingly produced by web applications, IoT devices, social media, and cloud services in formats such as JSON and XML\cite{zhang2018big, skoutas2007ontologybased, lampathaki2009business, douzis2018modular}. It is commonly stored in raw files or NoSQL DBMSs with flexible (or absent) schemas. This flexibility eases ingestion but makes it harder to understand structure and write correct queries. ``Schema discovery'' (or ``schema inference'') addresses this by deriving attributes and types from semi-structured datasets\cite{Garofalakis2000,Klettke15,Baazizi2017}.

Most prior approaches \cite{Izquierdo13,Ruiz15,Klettke15,Wang2015,Baazizi2017,Spoth2021,Mior2023,Yun2024} run as standalone algorithms on external frameworks such as Apache Spark~\cite{Zaharia2016}. For data already stored in a DBMS, this design has two practical drawbacks.

\emph{(1) Efficiency:} External pipelines introduce latency from data movement and operational overhead for connectors and jobs. Native, in-engine inference can avoid both.

\emph{(2) Flexibility and usability:} Many tools require users to materialize query results before inferring a schema, reducing automation for exploratory workflows.

We embed schema inference directly in the DBMS via new SQL functions that operate on both base datasets and query results. The design follows standard parallel query-processing patterns: inference runs per partition and is merged into a global result. Executing in-engine reuses DBMS metadata and avoids export, yielding at least a two-order-of-magnitude speedup over external methods.

\noindent\textbf{Relevance to Big Data.} Our approach supports governance workflows over evolving JSON (exploration, validation, and drift detection) while also improving infrastructure efficiency by executing inference in-engine and in parallel. Queryable inferred schemas enable lightweight audits (e.g., new fields, optional vs. required attributes, and validation against expected JSON Schemas) in ingestion and monitoring pipelines.

The key contributions of this paper are as follows:
\begin{itemize}
    \item We bring schema inference to the user level by exposing it as new SQL functions that operate over both base datasets and query results.
    \item We design and implement four schema inference functions in Apache AsterixDB~\cite{AsterixDB_PVLDB_2014}, namely Collection Schema Inference, Query Schema Inference, LSM Schema Inference, and Sample Schema Inference.
    \item We build on Schema Intermediate Structure (SIS) from a prior work \cite{Alkowaileet13} and provide a unified in-engine pipeline, including merge and JSON Schema conversion logic, to reconcile local schemas across partitions and sources.
    \item We provide an empirical performance evaluation on real-world datasets, comparing our in-engine schema inference with representative external approaches.
\end{itemize}
The paper is structured as follows: Section \ref{background} introduces JSON Schema and the relevant aspects of Apache AsterixDB. Section \ref{relatedWork} reviews related schema-inference and schema-management approaches. Section \ref{schemaInference} presents the design and implementation of our four native schema-inference functions. Section \ref{experiment} evaluates their performance and scalability against external approaches. Section \ref{conclusion} concludes the paper and outlines future work.

\section{Background}\label{background}

Semi-structured data is often stored without an explicit, enforced schema, which complicates data understanding and query formulation. Traditional relational DBMSs require predefined schemas, while NoSQL systems such as DynamoDB \cite{aws_key_value_database}, Couchbase \cite{couchbase_key_value_database}, and MongoDB \cite{mongodb_key_value_database} permit flexible or schema-optional records, allowing the structure of records in the same collection to vary over time. Schema inference addresses this gap by deriving a machine- and human-readable schema description (e.g., JSON Schema) from records, metadata, or representative samples.

This section reviews the schema format we target (JSON Schema), the aspects of Apache AsterixDB needed to understand our design, and the internal sources from which our functions can derive schema information.

\subsection{Schema Inference and JSON Schema}

\begin{listing}
\begin{lstlisting}[language=json]
{
  "Id": 1,
  "Name": "Loftus Cheek",
  "Peeve": "Bugs",
  "Friend": [ "Eden", "Luiz" ]
}
\end{lstlisting}
\caption{JSON Data Example for Athlete Catalog}
\label{json-data-example-product-catalogue}
\end{listing}

\begin{listing}
\begin{lstlisting}[language=json]
{
  "$schema": "https://json-schema.org/draft/2020-12/schema",
  "$id": "https://example.com/athlete.schema.json",
  "title": "Athlete",
  "type": "object",
  "properties": {
    "Id": {
      "type": "integer"
    },
    "Name": {
      "type": "string"
    },
    "Peeve": {
      "type": "string"
    },
    "Friend": {
      "type": "array",
      "items": {
        "type": "string"
      }
    }
  }
}
\end{lstlisting}
\caption{JSON Schema for Athlete Catalog}
\label{json-data-schema-example-product-catalogue}
\end{listing}

Various representations for schemas of JSON documents have been proposed in the literature, e.g., UML and class diagrams~\cite{Izquierdo13,Ruiz15}. In recent years, JSON Schema~\cite{Pezoa2016} became the de facto standard format for schemas of JSON documents~\cite{Spoth2021,Mior2023,Yun2024}.
For example, Listing~\ref{json-data-schema-example-product-catalogue} shows the schema for the document in Listing~\ref{json-data-example-product-catalogue} in JSON Schema format. The schema consists of an object that contains four properties (i.e., attributes). Next to basic functionality as shown in Listing~\ref{json-data-schema-example-product-catalogue}, the JSON Schema allows for elaborated concepts such as bounding the values of integers, limiting the number of elements in an array, or referencing repeating sub-schemas, through the use of validation vocabulary defined by its standard~\cite{json-schema}.

\subsection{Apache AsterixDB} \label{ApacheAsterixDB}

\begin{figure}
  \centering
  \includegraphics[width=0.9\linewidth]{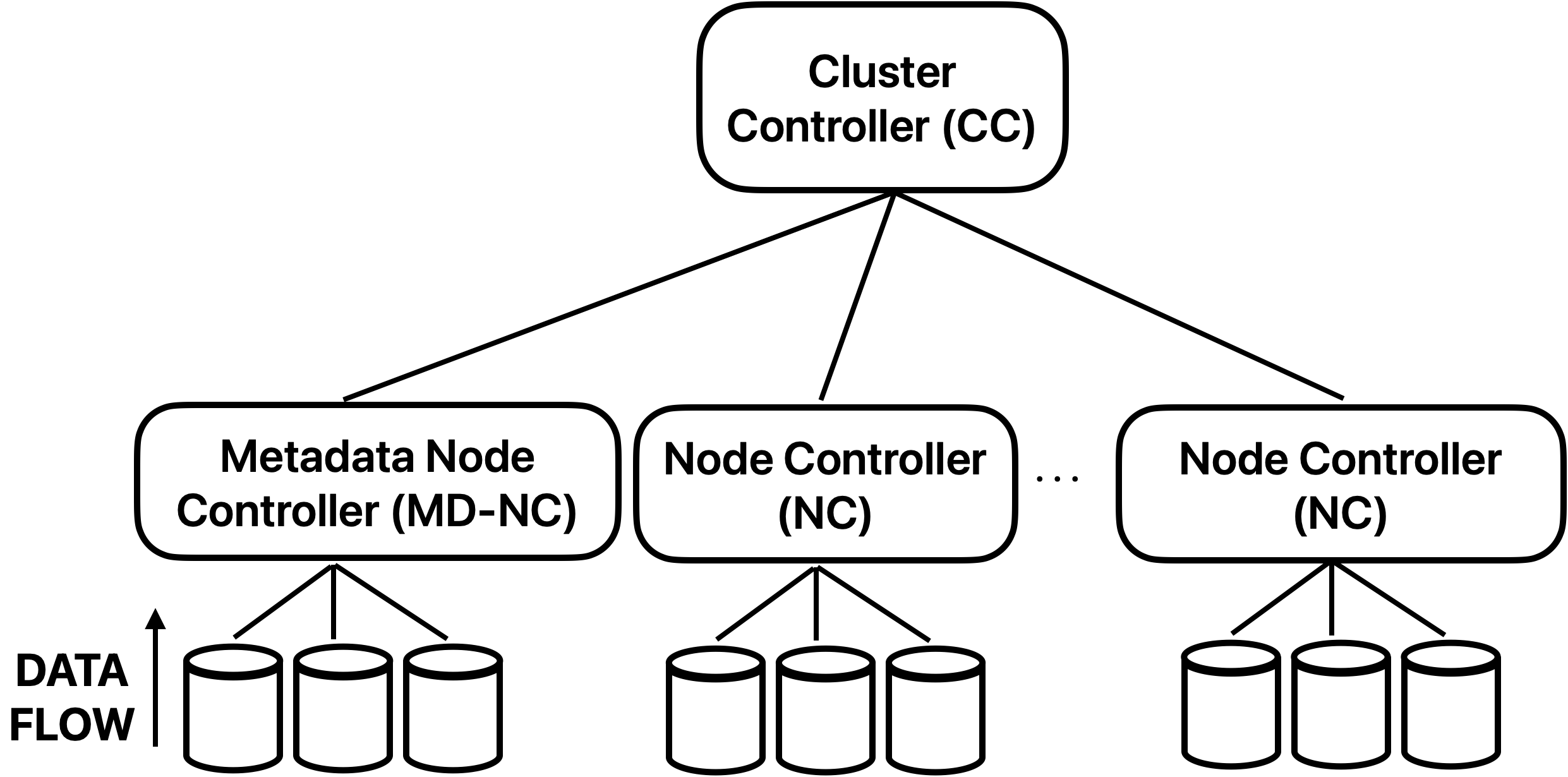}
  \caption{Apache AsterixDB architecture}
  \label{fig:asterixdb-architecture}
\end{figure}

Apache AsterixDB\cite{AsterixDB_ColumnarLSM_arXiv2111_11517,AsterixDB_SPE_2020_MemoryMgmt} is a Big Data Management System (BDMS) for semi-structured data, distributed over a shared-nothing cluster. Records are represented using the AsterixDB Data Model (ADM), a superset of JSON~\cite{AsterixDB_PVLDB_2014}, and are queried through SQL++, a SQL extension that supports path expressions on nested objects and arrays and distinguishes null, missing, and undefined values. A dataverse is AsterixDB's organizational unit, analogous to a database in a relational system; within a dataverse, users define data types and create datasets, which are collections of records. 

AsterixDB persists dataset records in Log-Structured Merge (LSM) B-tree indexes, stored either row- or column-oriented depending on the dataset's configuration.

AsterixDB supports open and closed datasets. Closed datasets enforce a fixed structure, with the schema stored once in the metadata. Open datasets allow records to carry fields beyond the declared type. For open datasets, defined attributes remain in the metadata, but extra fields are stored per-record, which can add storage overhead. When an open dataset is stored in columnar format, this overhead is reduced by inferring a shared schema per LSM component during compaction\cite{Alkowaileet13} rather than storing field names redundantly per record.

As illustrated in Figure~\ref{fig:asterixdb-architecture}, the cluster controller (CC) is the entry point for user requests, while the node controllers (NC) and the Metadata Node Controller (MD-NC) hold the data partitions and metadata, respectively, and execute queries in parallel across the cluster\cite{AsterixDB_PVLDB_2014}. The AsterixDB's optimizer also maintains a representative sample of each dataset triggered by the \texttt{ANALYZE} statement.

We selected Apache AsterixDB as our implementation and evaluation platform since it is a parallel big data management system purpose-built for managing and processing large volumes of semi-structured data through a declarative language (SQL++), making it a natural testbed for our schema inference techniques.

\section{Related Work}\label{relatedWork}

\subsection{JSON Schema-Inference Algorithms}
In the literature, numerous approaches for JSON schema inference have been presented. Typically, these algorithms infer a schema for each individual document in a MapReduce fashion and merge them hierarchically until a final schema is computed.
Early approaches by Izquierdo and Cabot~\cite{Izquierdo13} and Sevilla Ruiz et al.~\cite{Ruiz15} suggest a set of heuristic rules that allow them to identify different entities and references within the data.
In order to distinguish optional and required attributes, Klettke et al.~\cite{Klettke15} store metadata in the form of a Structural Identification Graph.
Baazizi et al.~\cite{Baazizi2017} expand on the work of Colazzo et al.~\cite{Colazzo2012TypingMJ} by discussing the trade-off between the precision and the succinctness of a schema. They develop two extreme merging strategies: (1) L-reduce only merges schemas with the same labels, which produces large but precise schemas; (2) K-reduce rigorously merges all schemas, which results in a concise schema with (potentially) many optional attributes.
Spoth et al.~\cite{Spoth2021} present a merging strategy based on a bi-clustering algorithm to identify entities and study the impact of sampling on precision and recall.
Mior~\cite{Mior2023} maintains monoid data structures (e.g., bloom filters) during merging in order to enrich inferred schemas with additional information such as minimum and maximum values.
Yun et al.~\cite{Yun2024} develop a bottom-up strategy that adopts the Minimum Description Length (MDL) from XML schema inference~\cite{Garofalakis2000} to navigate the search space.
Further algorithms have been proposed by Wischenbart et al.~\cite{Wischenbart2012} and Frozza et al.~\cite{Frozza2018}.

Most of the above approaches are implemented as standalone algorithms (often on external processing platforms such as Apache Spark), requiring users to extract or materialize data outside the DBMS before inferring a schema.

\subsection{Schema-Guided Storage and Relationalization}
In a system context, inferred or extracted schemas are often used to organize storage layouts or to relationalize semi-structured data. Durner et al.~\cite{Durner2021} (JSON Tiles) partition documents into groups with similar attributes and extract a local schema for each group.
Similarly, DiScala and Abadi~\cite{DiScala2016} develop an unsupervised learning approach to transform JSON into relations.
Within Apache AsterixDB, Alkowaileet et al.~\cite{Alkowaileet13} introduce a tuple compactor framework that infers a schema during ingestion to reduce storage overhead.

\subsection{Schema Management and Queryable Schema Inference}
Wang et al.~\cite{Wang2015} introduce a framework that supports inferring, managing, and querying schemas in a specialized repository.

\noindent\textbf{Research gap.} Prior work largely (i) infers schemas externally using data-processing pipelines (often on platforms such as Apache Spark~\cite{Zaharia2016}), (ii) manages inferred schemas in specialized repositories~\cite{Wang2015}, or (iii) exploits schemas internally for physical organization or relationalization~\cite{Durner2021,DiScala2016,Alkowaileet13}. In contrast, our work makes schema inference a native, declarative capability in a parallel DBMS, exposing a unified interface for inferring schemas from query results, record scans, stored metadata, and database-maintained samples.

\section{Schema Inference as a SQL Function} \label{schemaInference}

\begin{figure}
    \centering
    \includegraphics[scale=0.05]{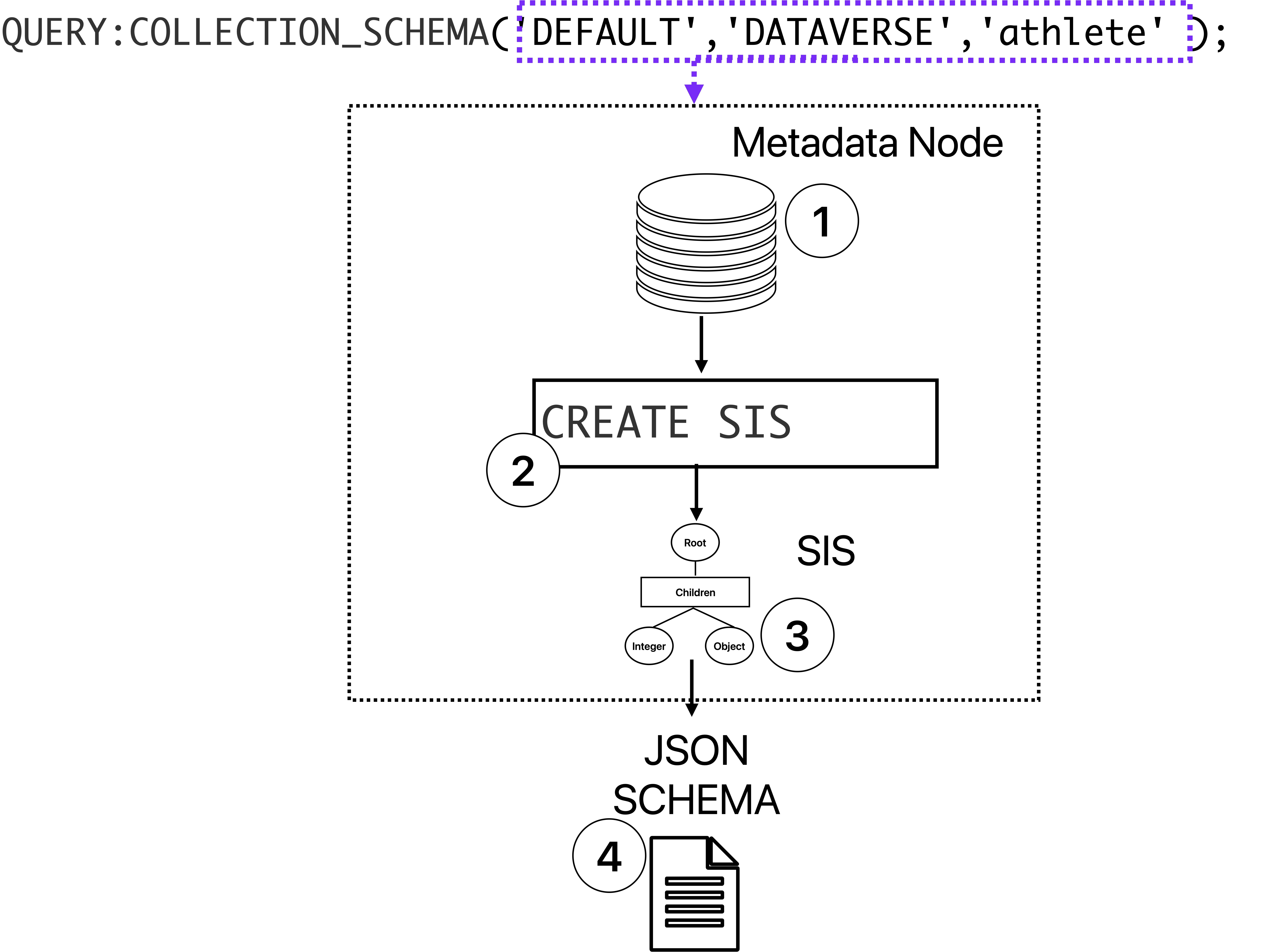}
\caption{SQL Query and schematic execution plan of Collection Schema Inference}
\label{fig:query0exec}
\end{figure}

The implementation of schema inference as an SQL function offers several advantages, including users' familiarity with SQL functions and the ability to infer the schema of both query results and base datasets. These approaches leverage the existing database architecture to enable parallel record processing, exploit metadata, and apply log-structured merge (LSM) optimization to columnar storage. In doing so, it demonstrates how different database architectures and storage formats can be utilized to infer and derive a schema within a NoSQL database.
We have implemented four schema inference operations in Apache AsterixDB:
\begin{enumerate}
    \item \emph{Collection Schema Inference} generates a JSON schema from the metadata of a dataset defined as closed (i.e., structured data). As shown in Fig.~\ref{fig:query0exec}, the user-defined schema for the dataset is fetched from the metadata node and transformed according to the JSON Schema specification. A sample query for this operation is:

\begin{lstlisting}[
      language=SQL,
      basicstyle=\ttfamily\scriptsize,
      breaklines=false,
      columns=fullflexible,
      xleftmargin=0pt
    ]
COLLECTION_SCHEMA('Default','Sport','athlete');
    \end{lstlisting}

    where 'Default', 'Sport', and 'athlete' are the namespaces of the database, dataverse, and dataset, respectively. AsterixDB always has a built-in database named "Default". This provides the user an exploratory tool to understand the dataset.
    \item \emph{Query Schema Inference} derives the JSON schema from the results of a query, which may include one or more datasets. A sample query for this operation is:

\begin{lstlisting}[
      language=SQL,
      basicstyle=\ttfamily\scriptsize,
      breaklines=false,
      columns=fullflexible,
      xleftmargin=0pt
    ]
ARRAY_SCHEMA((
  SELECT *
  FROM coach   AS c
  JOIN athlete AS at
    ON  c.academy_id = at.academy_id
    AND c.coach_id   = at.coach_id
  ORDER BY c.salary
));
    \end{lstlisting}
    Queries used in this way can involve JOINs, GROUP BY clauses, or even simple SELECT statements. This gives the user a tool for exploratory analysis of their query, covering aspects that range from verifying correctness to assessing performance based on the query’s output.
    \item \emph{LSM Schema Inference} leverages the schema information stored in each LSM component to derive the JSON schema for records stored in columnar format. One key use case is detecting data drift during data loading, since the columnar format retains the full superset of the dataset’s schema in the most recent LSM component. A representative query, similar to the first operation, uses the namespace of database, dataverse, and dataset namespace, for example:

\begin{lstlisting}[
      language=SQL,
      basicstyle=\ttfamily\scriptsize,
      breaklines=false,
      columns=fullflexible,
      xleftmargin=0pt
    ]
CURRENT_SCHEMA('Default', 'Sport', 'athlete');
    \end{lstlisting}

    This scenario is especially relevant for validating ETL data pipelines to identify schema drift, and it can be automated because JSON schema is both human-readable and machine-readable.
    \item \emph{Sample Schema Inference} derives the JSON schema from sampled records of a dataset. As the first and third operations, we use the namespace of database, dataverse, and dataset. Assuming `ANALYZE` has been executed beforehand, the sampled data can give users insight into the sampled records for database optimization and help them understand the overall schema of the dataset. A sample query is:
    \begin{lstlisting}[
      language=SQL,
      basicstyle=\ttfamily\scriptsize,
      breaklines=false,
      columns=fullflexible,
      xleftmargin=0pt
    ]
SAMPLE_SCHEMA('Default', 'Sport', 'athlete');
    \end{lstlisting}
\end{enumerate}

\begin{figure}
    \centering
    \includegraphics[scale=0.048]{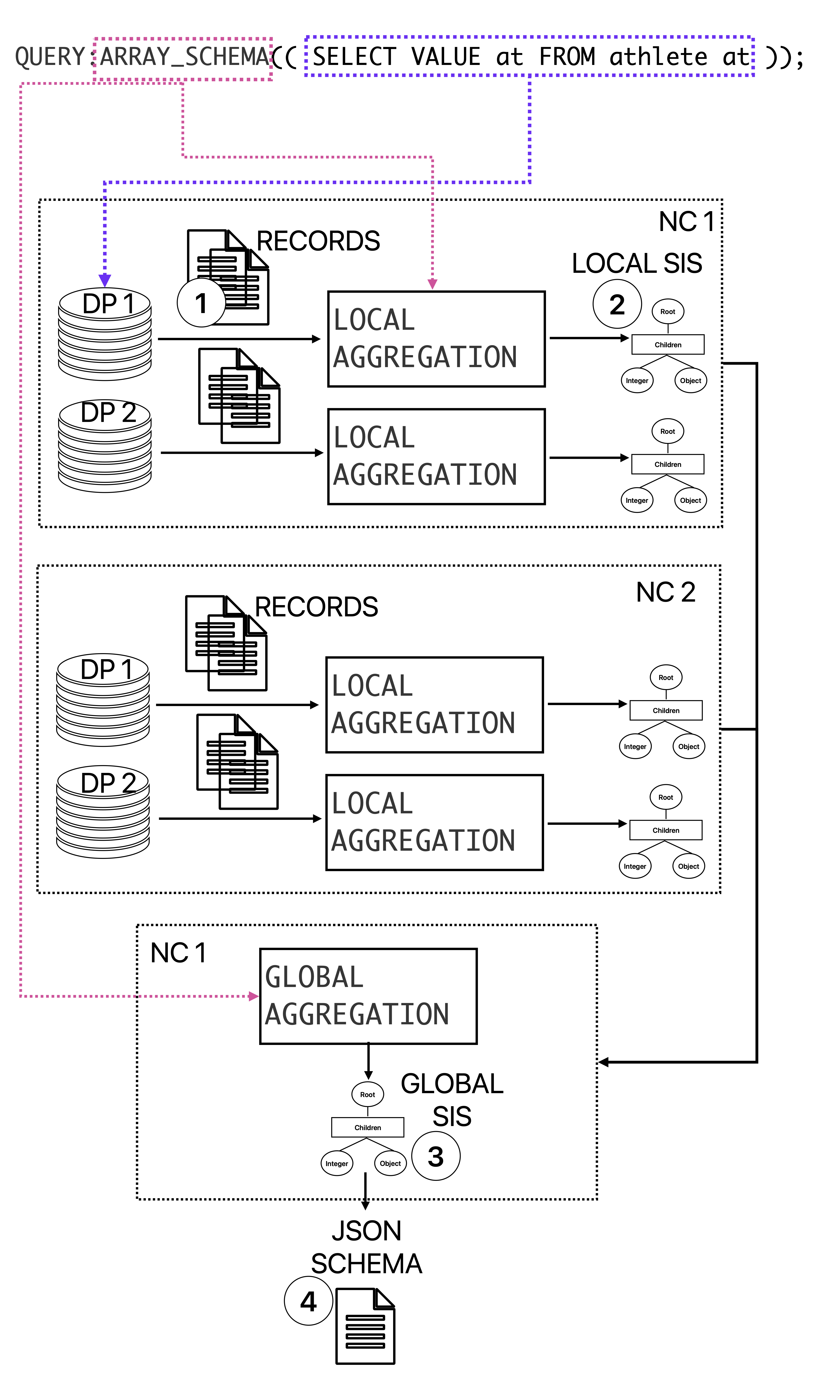}
\caption{SQL Query and schematic execution plan of Query Schema Inference}
\label{fig:queryexec}
\end{figure}
\begin{figure}
    \centering
    \includegraphics[scale=0.048]{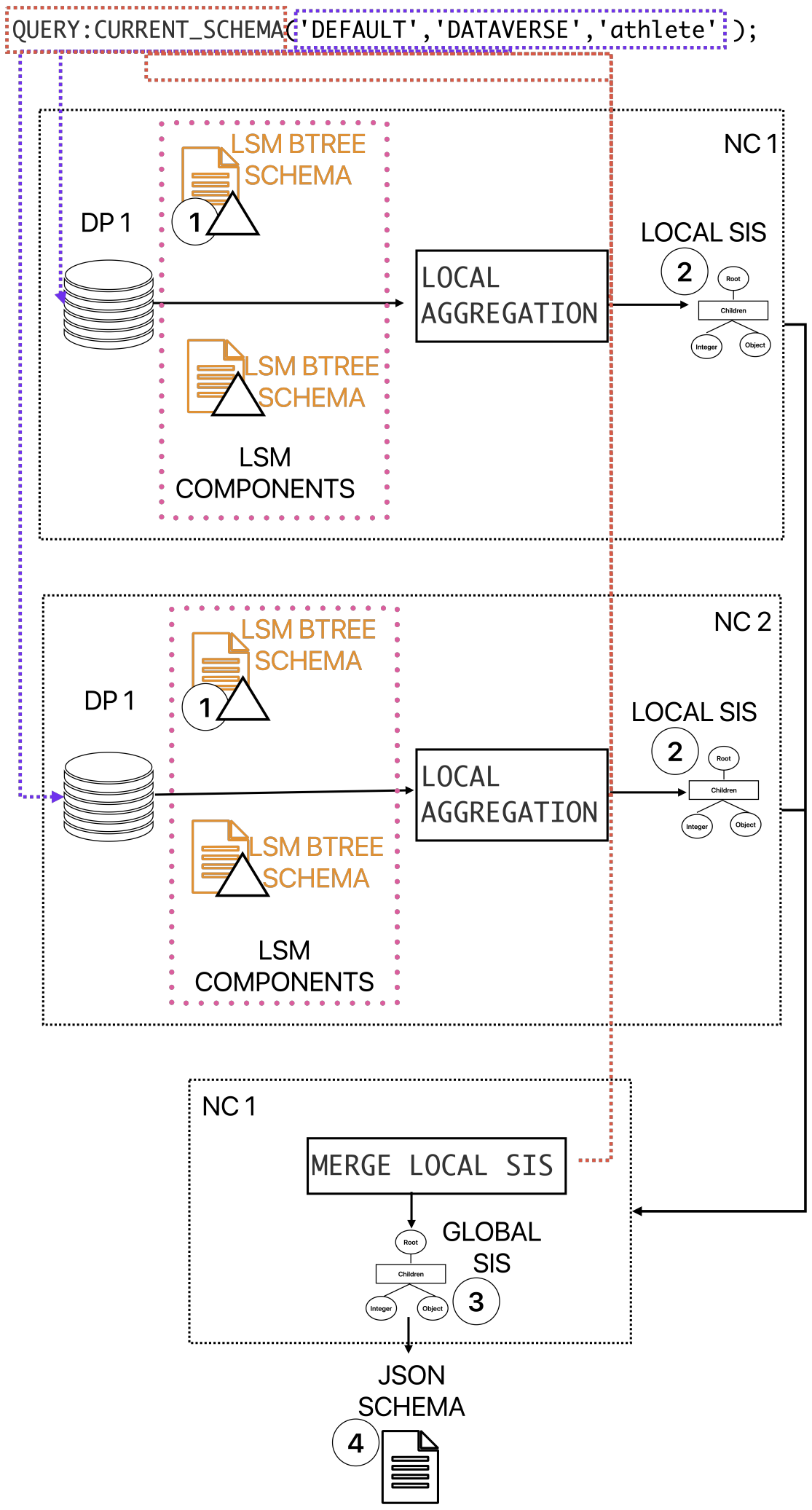}
\caption{SQL Query and schematic execution plan of LSM Schema Inference}
\label{fig:query3exec}
\end{figure}
\begin{figure}
    \centering
    \includegraphics[scale=0.3]{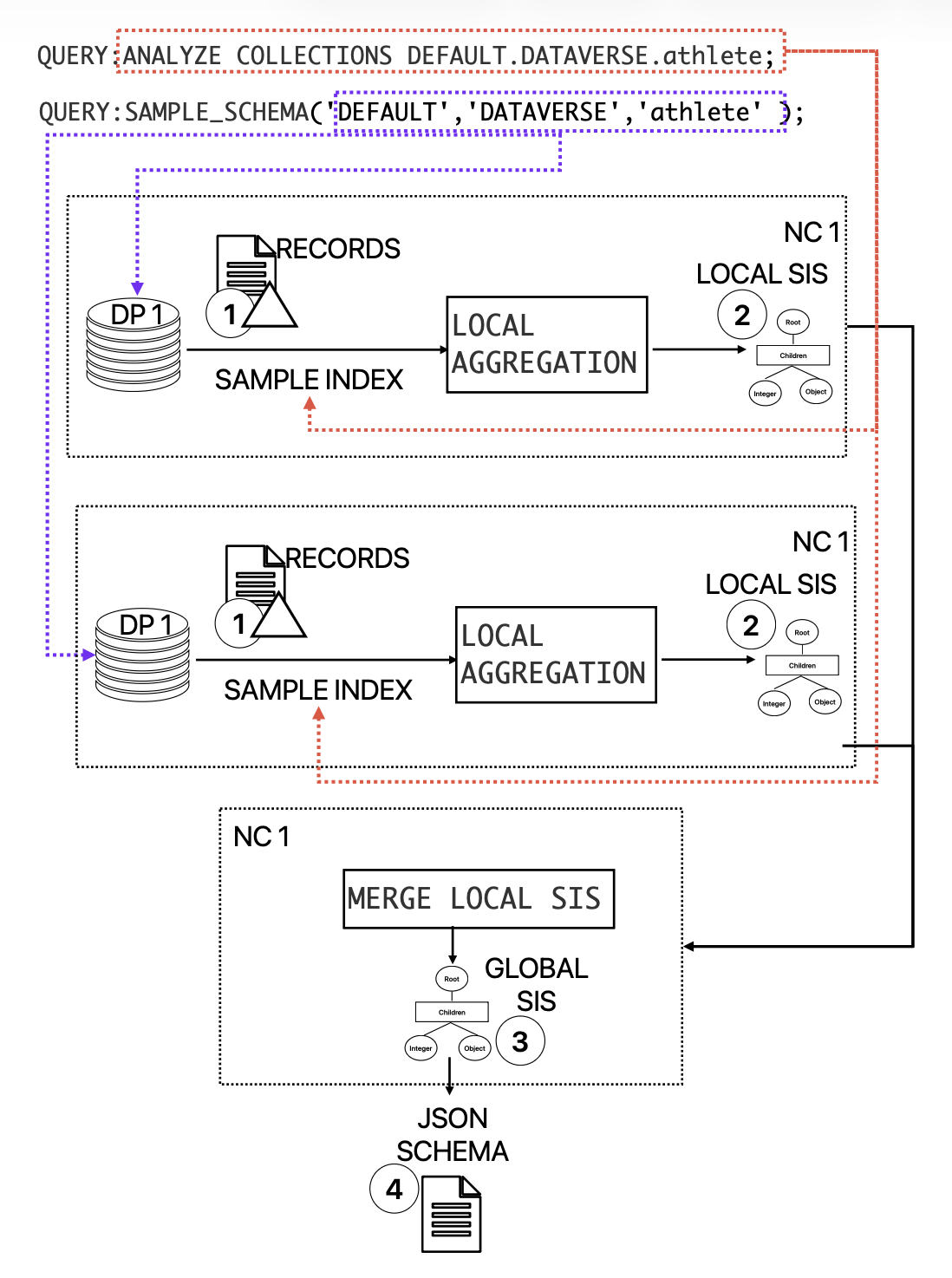}
\caption{SQL Query and schematic execution plan of Sample Schema Inference}
\label{fig:query4exec}
\end{figure}

These operations rely on the \emph{Schema Intermediate Structure (SIS)}, a data structure specifically designed to represent records together with their associated schemas. Transformations over SIS reconcile schemas across one or more partitions into a single representative schema for the dataset, described in more detail in the following sections. Figures~\ref{fig:query0exec}, \ref{fig:queryexec}, \ref{fig:query3exec}, and \ref{fig:query4exec} show the workflow of Collection Schema Inference, Query Schema Inference, LSM Schema Inference, and Sample Schema Inference, respectively.

The following subsections describe the structure of the SIS, how it is employed within each function and its associated components, and the algorithm used to derive the JSON Schema of the dataset.

\subsection{Schema Intermediate Structure}

The \emph{Schema Intermediate Structure (SIS)}, a tree-based structure capable of capturing hierarchical organization, is used to represent the structure of records and be transformed into a JSON Schema. The \emph{SIS} builds on previous work of \cite{AsterixDB_ColumnarLSM_arXiv2111_11517}, but with an additional mechanism to help merge two \emph{SIS} structures. Each \emph{SIS} node represents a component of the \emph{ADM}.

The nodes of the \emph{SIS} are Primitive, Composite (Array, Multiset, or Object), and Union. We will describe how these nodes aim to model the ADM. 
Nodes can be categorized into three distinct types:
\begin{enumerate}
    \item Primitive Nodes: These represent fields whose values are atomic (e.g., strings, integers). Primitive Nodes encapsulate basic data types that do not require further decomposition. 
    \item Composite Nodes: These nodes represent fields that contain nested levels of data, such as objects and arrays. Composite Nodes represent complex data structures with hierarchical relationships.
    \item Union Nodes: These nodes define fields that can have multiple types. Union Nodes achieve this flexibility by allowing a single field to be associated with two or more data types, enabling the merging of contradictory fields into one when schemas differ between two records or between two schemas.
\end{enumerate}

Within the \emph{SIS}, a global dictionary is maintained that associates each field name with a unique identifier (ID). These unique IDs are subsequently referenced during the construction of each Node, thereby reducing the per-Node storage overhead. Table \ref{tab:Field_Name_dictionary} presents an example of such a dictionary for a document corresponding to the example shown in Listing \ref{json-data-example-product-catalogue}.

\begin{table}\small
  \centering
  \caption{Dictionary-encoded Field Names}
  \label{tab:Field_Name_dictionary}
  \begin{tabular}{cl}
    \toprule
    FieldNameID & Field Name \\
    \midrule
    1 & Id \\
    2 & Name \\
    3 & Peeve \\
    4 & Friend \\
    \bottomrule
  \end{tabular}
\end{table}

\begin{figure}
    \centering
    \includegraphics[scale=0.042]{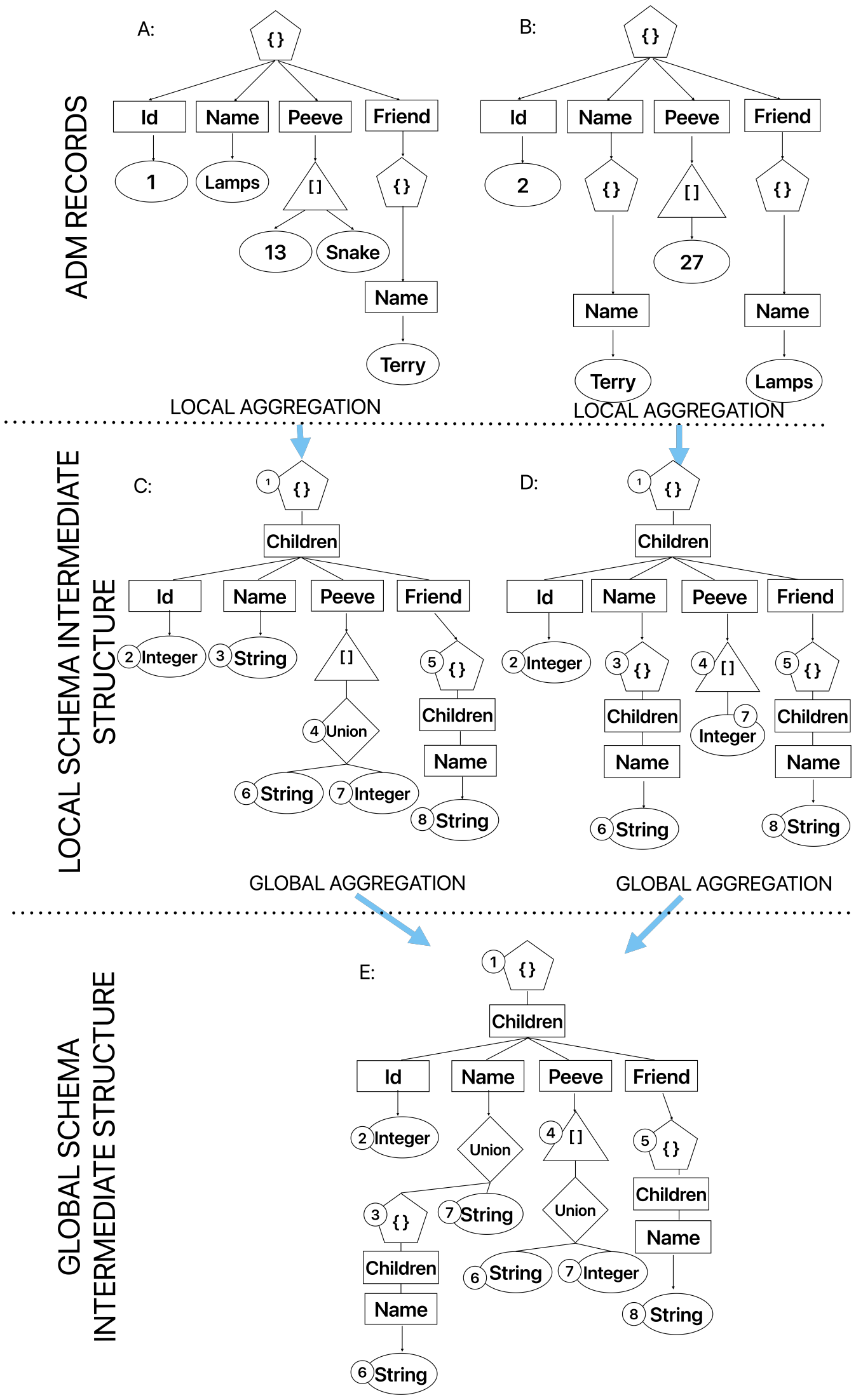}
\caption{Visualization of ADM Trees labeled ``A" and ``B" and \emph{SIS} labeled ``C", ``D" and ``E" in Schema Inference Operation. Object nodes are represented as pentagons with the symbol ``\{ \}", array nodes as triangles with the symbol ``[ ]", keys as rectangles, and primitives as ellipses.}
\label{fig:exampleADMSIS}
\end{figure}

An example of the \emph{SIS} is illustrated in Fig. \ref{fig:exampleADMSIS}  labeled as ``C" and ``D". The next section will describe in detail the relation between source data and JSON Schema.

\subsection{Schema Inference Mechanism}
Although the four functions ingest different inputs, they can each be decomposed into the same two-step procedure: \emph{Source Data to SIS} and \emph{Merge SIS}. The \emph{Source Data to SIS} step maps the function's input—dataset metadata, query-result tuples, tuples sampled from the \texttt{ANALYZE} index, or an LSM component's stored schema—into one or more SIS instances. When multiple instances are produced, the \emph{Merge SIS} step combines them into a single global SIS. Given a global SIS, the subsequent conversion to JSON Schema is identical for all four functions.

\subsubsection{Source Data to SIS}\label{Step1}

For Query Schema Inference (Fig. 3, labeled ``1" to ``2") and Sample Schema Inference (Fig. 5, labeled ``1" to ``2") each tuple: a query result row, or a sampled row from the `ANALYZE` index, is walked field by field by Algorithm 1, which creates nodes of the SIS using Algorithm 2, or, if a field's type conflicts with a node already created for it, Algorithm 3 folds both types into a Union node. This conflict can happen within and across tuples: if a field's value is an array containing both an integer and a string as seen in Fig. \ref{fig:exampleADMSIS} under the field `Friend' of the labeled record and SIS `A' and `C' respectively, Algorithm 3 fires the moment the second value is seen, before any other tuple is even read.

For Collection Schema Inference (Fig. 2, labeled ``1" to ``2"), a closed dataset's metadata already stores exactly one type per field, so there's no array of mixed values to iterate and no conflict to resolve; the function reads the metadata's key-value pairs and builds each SIS node directly, using Algorithms 1 and 2.

LSM Schema Inference (Fig. 4, step ``1"): does no computation in this step. Each LSM component in columnar storage already carries its own SIS-shaped schema, produced earlier during columnar compaction. For this function, the Source Data is a lookup rather than a computation.

\subsubsection{Merge SIS}\label{Step2}
Wherever Section \ref{Step1} produces more than one SIS instance which could be one per query partition, one per sampled partition, or one per LSM component; those instances are reconciled into a single global SIS by Algorithm 4, applied field by field via a DFS walk:

\begin{enumerate}
    \item Match: if a field with the same identifier and the same type is already present, it's kept once and the duplicate is discarded.
    \item New: if the field is new, it's inserted via Algorithm \ref{alg:create-node}.
    \item Conflict: if the field's identifier matches but its type doesn't, it's folded into or an existing Union is extended with another Union node via Algorithm \ref{alg:add-union}, the same routine Section \ref{Step1} uses, now triggered by conflict of types across partitions.
\end{enumerate}

This is where the ``Id"/``Peeve"/``Friend" example (Fig. \ref{fig:exampleADMSIS}) plays out concretely: ``Id" appears identically in both local structures labeled ``C" and ``D" and is kept once as seen in ``E"; ``Peeve" is already a Union in each local structure, so the two Unions are combined and the repeated type is not duplicated; ``Friend", a composite field, is merged recursively; the same three checks (match, new, conflict) are applied at every level of its nested structure, not just at the top.

This step is where Fig. \ref{fig:queryexec} ("local aggregation" → "global aggregation") and Fig. \ref{fig:query4exec} follow the pattern directly. For ``Current\_Schema" in Fig. \ref{fig:query3exec}, because an LSM component's SIS already exists per component, both the local and global aggregation use Algorithm \ref{alg:global-agg} for first merging the per-component SIS instances within a node into one local SIS, then merging those local SIS instances across nodes into the global SIS. 

For ``Collection Schema", since there's only one metadata record and nothing is split across partitions, there's nothing to merge. The SIS produced in Section \ref{Step1} is the global SIS.

\subsubsection{Global SIS to JSON Schema}

Once a global SIS exists, every function converts it to JSON Schema the same way, via a DFS traversal of the SIS tree:

\begin{enumerate}
    \item a Primitive node becomes an object with a `type' keyword holding its data type.
    \item a Composite node is attached to its parent using `properties' (for an object) or `items' (for an array), and its children are resolved the same way, recursively.
    \item a Union node is expressed by listing every member type under ``oneOf".
\end{enumerate}

This is the step labeled `4' in Figs. \ref{fig:query0exec}, \ref{fig:queryexec}, \ref{fig:query3exec} and \ref{fig:query4exec}.

\algrenewcommand\algorithmicindent{1.0em}%
    \begin{algorithm}\scriptsize
    \caption{\texttt{computeSIS} - Record to \emph{SIS}}
    \label{alg:local-agg}
    \begin{algorithmic}
    \State \textbf{Input:} Records $record$
    \State \textbf{Output:} Schema Intermediate Structure $SIS$
    \State $currentNode \gets$ \texttt{node}(($\varnothing$))
        \For{$field$ \textbf{in} $record$}
            \If{$field.name$ \textbf{in} $currentNode$}
                \State $node \gets currentNode[field.name]$
                \If{$node.type$ \textbf{is not} $field.type$}
                    \State $currentNode[field.name] \gets$\newline
                    \hspace*{5em} \texttt{createUnionNode}($node.type$, $field$)
                \EndIf
            \Else
                \State $currentNode[field.name] \gets$ \texttt{createNode}($field$)
            \EndIf
        \EndFor
    \Return $currentNode$
    \end{algorithmic}
\end{algorithm}
\begin{algorithm}\scriptsize
    \caption{\texttt{createNode}}
    \label{alg:create-node}
    \begin{algorithmic}
    \State \textbf{Input:} Field/Node $f$
    \State \textbf{Output:} SIS $node$
    \If{$f$ \textbf{has} children}
        \State $node \gets$ \texttt{node}($f.type$)
        \For{$nestedField$ \textbf{in} $f.children$}
            \State $node.children$ $\gets$ $node.children$ $\cup$\newline
            \hspace*{3em} (\texttt{createNode}($nestedField$))
        \EndFor
    \Else
        \State $node \gets$ \texttt{node}($f.type$)
    \EndIf
    \Return $node$
    \end{algorithmic}
\end{algorithm}
\begin{algorithm}\scriptsize
    \caption{\texttt{createUnionNode}}
    \label{alg:add-union}
    \begin{algorithmic}
    \State \textbf{Input:} SIS node $node$ and field / node $f$
    \State \textbf{Output:} Union node $uNode$
    \State $uNode \gets$ \texttt{union}(($\varnothing$))
    \If{$node.type$ \textbf{is not} $f.type$}
        \If{$node.type$ \textbf{is} 'Union'}
            \State $node.child$ $\gets$ $node.child$ $\cup$ \texttt{createNode}($f.type$)
            \State $uNode$ $\gets$ $node$
        \Else
            \State $uNode$ $\gets$ $uNode.child$ $\cup$ \texttt{createNode}($f.type$) $\cup$ \texttt{createNode}($node.type$) 
        \EndIf
    \EndIf
    \Return $uNode$
    \end{algorithmic}
\end{algorithm}
\begin{algorithm}\scriptsize
    \caption{\texttt{mergeSIS} - Local \emph{SIS} to Global \emph{SIS}}
    \label{alg:global-agg}
    \begin{algorithmic}
    \State \textbf{Input:} Collections of locally aggregated SISs $C$
    \State \textbf{Output:} Globally merged SIS $globalSIS$
    \State $currentNode \gets$ \texttt{node}(($\varnothing$))
    \For{$SIS$ \textbf{in} $C$}
        \For{$node$ \textbf{in} $SIS$ in DFS traversal}
            \If{$node.name$ \textbf{in} $currentNode$}
                \State $existingNode \gets currentNode[node.name]$
                \If{$node.type$ \textbf{is} 'Union'}\\
                    \Comment{Combines two nodes, returning a single union node }
                    \State $currentNode[node.name] \gets$\newline
                    \hspace*{5em} \texttt{createUnionNode}($node$, $existingNode$)
                \ElsIf{$existingNode.type$ \textbf{is} 'Union'}
                \State $currentNode[node.name] \gets$\newline
                    \hspace*{5em} \texttt{createUnionNode}($existingNode$, $node$)
                \ElsIf{$node.type$ \textbf{is not} $existingNode.type$}
                    \State $currentNode[node.name] \gets$\newline
                    \hspace*{5em} \texttt{createUnionNode}($node.type$, $existingNode.field$)
                \EndIf
            \Else
                \State $currentNode[node.name] \gets$\newline
                \hspace*{4em} \texttt{createNode}($node$)
            \EndIf
        \EndFor
    \EndFor
    \Return $currentNode$
    \end{algorithmic}
\end{algorithm}



The resulting JSON Schema is then sent to the user executing the schema inference function. By integrating schema inference with existing database operations, we simplify the process of understanding complex datasets and handling unstructured data. Implementations of our four functions -``Collection Schema Inference", ``Query Schema Inference", ``LSM Schema Inference", and ``Sample Schema Inference"- are available on GitHub \cite{calvin2024asterixdb}.

\section{Experiments}\label{experiment}
This section presents an experimental analysis of our proposed schema inference functions in Apache AsterixDB, followed by a comparison with related work. We evaluate (i) \emph{correctness} via JSON Schema conformance and record-level validation/recall, and (ii) \emph{performance and scalability} via runtime, speed-up, and scale-up experiments. We then compare Apache AsterixDB's performance with approaches by Baazizi et al. (2017)~\cite{Baazizi2017}, Spoth et al. (2021)~\cite{Spoth2021}, and Mior et al. (2023)~\cite{Mior2023}.

\subsection{Configurations and Settings}\label{configurations}

We designed and conducted our experiments using a cluster of Intel NUC machines. Each node in the cluster features an 11th Gen Intel(R) Core(TM) i7-1165G7 CPU, operating at 2.80GHz. This single-socket processor has 4 physical cores, each supporting 2 threads via Intel's Hyper-Threading technology, providing a total of 8 logical CPUs per node. Each node is equipped with 64 GB of RAM and 2TB of SSD storage. The nodes are interconnected using a 2.5 Gbps Ethernet network, with a connection latency of less than 1 millisecond.

To evaluate schema inference in Apache AsterixDB, we deployed AsterixDB on a cluster with one cluster controller (CC). The numbers of NCs and DPs vary by experiment; ``NCs" denote individual Intel NUC machines, and ``DPs" denote the data partition configuration.

 To constrain memory usage and limit OS-level caching effects, we reduced available RAM on each NC by running a background process that allocates (via \texttt{malloc}) and holds 55~GB of the 64~GB of main memory throughout each run. The remaining memory was designated for the experimental setup, which includes the memory allocated to Spark and Apache AsterixDB during program execution, as well as the requirements of the operating system.

Speed-up and Scale-up were not evaluated for (1) Collection Schema Inference, (2) LSM Schema Inference, or (3) Sample Schema Inference due to characteristics of the data source. Specifically, each dataset is associated with exactly one schema (i.e., the schema size is constant), the number of records substantially exceeds the number of components generated in the LSM, and the size of the sampled data remains fixed. Consequently, these conditions preclude a meaningful assessment of performance improvements for the aforementioned inference tasks.

The queries for each experiment were run for 11 iterations, where we report the average execution time of the last 10 iterations. To mitigate the impact of caching, we cleared the Linux file system cache after each iteration.
Per-experiment settings (number of NCs, number of DPs, and dataset size) are stated in each experiment description.
\emph{Reproducibility.} We report hardware, cluster, and runtime configurations, and we use publicly available datasets (with citations) to make the evaluation reproducible; our experiment query templates and configuration files can be shared alongside the paper.
Next, we will discuss and analyze the results of each experiment individually.

\begin{table*}[ht]
\centering
\scriptsize
\caption{Real datasets and descriptive statistics used in Exp. 1 \& 4, where bracketed values denote $[\min,\max]$ across records and $\mu$ denotes the average.}
\begin{tabularx}{\textwidth}{|X|X|X|X|X|X|X|X|}
\hline
\textbf{Statistics} & 
\textbf{Y\_Checkin} & \textbf{Y\_Business} & 
\textbf{Y\_Tip} &
\textbf{Pharma} &  \textbf{Y\_User}  &  
\textbf{Y\_Review} & \textbf{GitHub} \\ \hline
\textbf{Dataset Size} & 274MB & 114MB  & 173MB & 157MB  & 3.2GB & 5GB & 51GB \\ \hline
\textbf{\# Recs} & 131930 & 150346  & 908915 & 239930  & 1987897 & 6990280 & 10649574 \\ \hline
\textbf{\# Nodes/Recs} & {[5, 5]} & {[29, 109], $\mu$ = 55.7} & {[11, 11]}  & {[23, 1001], $\mu$ = 61.2} & {[45, 45]}  & {[19, 19]} & {[45, 591273], $\mu$ = 322.67} \\ \hline
\textbf{\# Objects} & {[1, 1]} & {[1, 3], $\mu$ = 2.7} & {[1, 1]} & {[3, 3]}   & {[1, 1]} & {[1, 1]} & {[1, 17917], $\mu$ = 14.11}  \\ \hline
\textbf{\# Keys}  & {[2, 2]} & {[14, 54], $\mu$ = 27.3}& {[5, 5]} & {[11, 500], $\mu$ = 30.1}   & {[22, 22]} & {[9, 9]} & {[22, 286678], $\mu$ = 153.78}  \\ \hline
\textbf{Max Depth}  & {[2, 2]} & {[2, 4], $\mu$ = 3.9}& {[2, 2]}& {[2, 5], $\mu$ = 3.2}   & {[2, 2]}  & {[2, 2]} & {[2, 5], $\mu$ = 3.18}  \\ \hline
\end{tabularx}
\label{tab:dataset-statistics}
\end{table*}

\subsection{Datasets}\label{datasets}
In our experimental design, we prioritized real-world datasets for a realistic evaluation of our schema inference approach. For Exp. 2 and 3, we used a Twitter dataset with 17 million tweets totaling 220 GB. The datasets used for Exp. 1 \& 4 included GitHub, Yelp, and Pharma datasets \cite{YelpDataset,GithubDataset,PrescriptionDataset}, consistent with prior studies \cite{Mior2023,Spoth2021}. The datasets utilized for Exp. 1 \& 4 are listed in Table \ref{tab:dataset-statistics}, with the prefix ``Y\_" denoting the ``Yelp'' datasets. This table highlights diverse dataset properties, including the number of records, nodes, objects, keys, and max depth for each dataset, with the first element in an array denoting the minimum value of the property and the second element denoting the maximum value. $\mu$ denotes the average.

\subsection{Exp. 1: Schema Inference Correctness} \label{correctness}
This experiment assesses the correctness of AsterixDB’s schema-inference functions. The JSON Schema specification defines the keywords and syntax used to describe valid JSON records. In this context, correctness means (1) producing a JSON Schema that conforms to the specification and (2) successfully validating this schema against the dataset from which it was inferred. We satisfy these two conditions by using the Python library \cite{python_jsonschema_validate}, which is compliant with the JSON Schema specification \cite{jsonschema2020}, and validating every record against the inferred schema. Any invalid JSON Schema would be rejected by the library; in all our runs, the inferred schemas were valid according to the specification. For the second criterion, we use recall, defined as the ratio of records that are validated by the inferred JSON Schema to the total number of records.

We run Exp.~1 on a single NC with a single DP, using the real datasets described in Section~\ref{datasets} and summarized in Table~\ref{tab:dataset-statistics}. The inferred schemas are from the following schema inference functions: Query Schema Inference, LSM Schema Inference, and Sample Schema Inference. Collection Schema Inference was excluded from this experiment because Apache AsterixDB does not store records that violate the user-defined schema.

Across these datasets, LSM Schema Inference  and Query Schema Inference achieve perfect recall (1.00) in every completed run for all datasets. Sample Schema Inference likewise has perfect recall for all datasets except for ``Y\_business". The recall fell to 0.99 where 103 of 150,346 records fail as the sampled records did not observe nullable values for some of the keys.  

\subsection{Exp. 2: Query Schema Inference Speed-Up Evaluation} \label{speedup}

This experiment evaluates the performance improvements of our Query Schema Inference function under controlled conditions, maintaining constant dataset size while increasing the number of DPs leads to increasing number of I/O and computation threads up to the number of CPU cores, hence increasing computation resources. This experiment aims to evaluate the performance gain of the system when dataset size remains the same, but the computation power of the system is increased, following Speed-Up definition. For each cluster configuration, we modify the number of DPs from 1 to 2,4, and 8. Each cluster configuration will have 1, 2 and 4 NCs.

\begin{figure}
    \centering
    \includegraphics[width=0.8\linewidth]{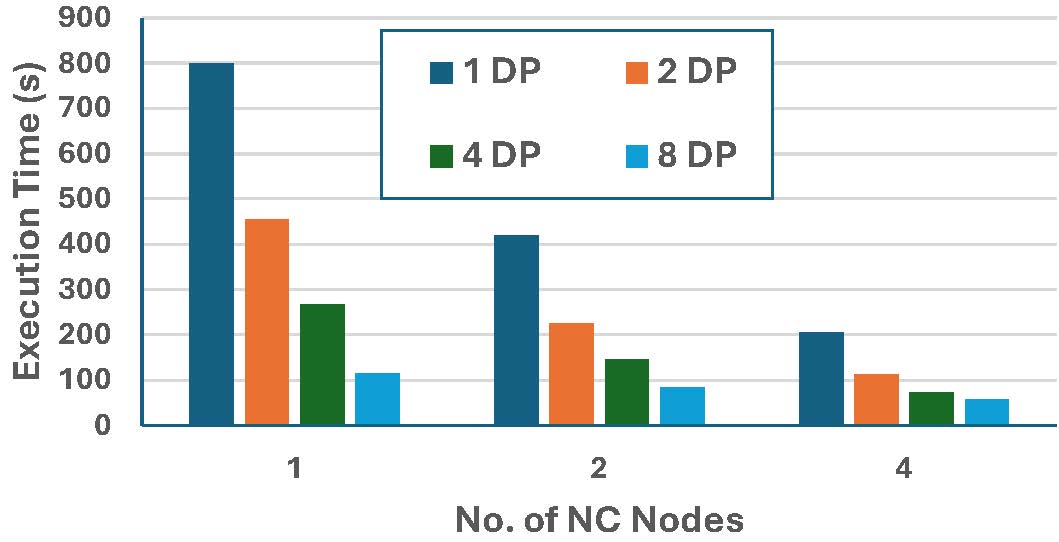}
\caption{Speed-Up Evaluation of AsterixDB's Query Schema Inference}
\label{fig:dpsu}
\end{figure}

Fig. \ref{fig:dpsu} shows that increasing DPs reduces query runtime across all NC configurations. Doubling DPs in each setting reduces execution time to slightly more than half, which is closely in line with the expected results of a Speed-Up evaluation. The deviation from perfect halving is due to the global phase, a sequential step that does not gain from parallel processing.

\subsection{Exp. 3: Query Schema Inference Scale-Up Evaluation}\label{scaleup}

\begin{figure}
    \centering
    \includegraphics[width=0.55\linewidth]{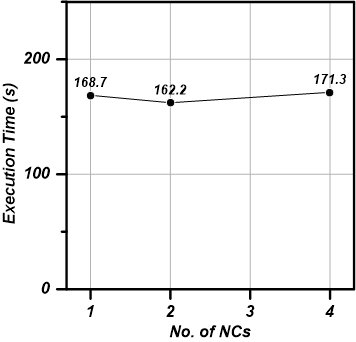}
    \caption{Scale-Up Evaluation of AsterixDB's Query Schema Inference}
    \label{fig:scaleup}
\end{figure}

In this experiment, we evaluate the scalability of Apache AsterixDB Query Schema Inference approach by proportionally increasing both the data size and the number of NCs, successively doubling them. Starting with 55 GB of tweets on 1 NC and consistently keeping the number of DP equal to 1 to avoid inter-core interference, we scaled up to 2 and 4 NCs. As Fig. \ref{fig:scaleup} shows, our Query Schema Inference approach can effectively scale with the increased number of worker nodes and data size, providing a robust and consistent performance in line with the expected result from a Scale-Up test.

\subsection{Exp. 4:  Comparison with Other Approaches}\label{benchmark}
\begin{figure*}
    \centering
    \hspace*{-0.4cm}
    \includegraphics[scale=0.55]{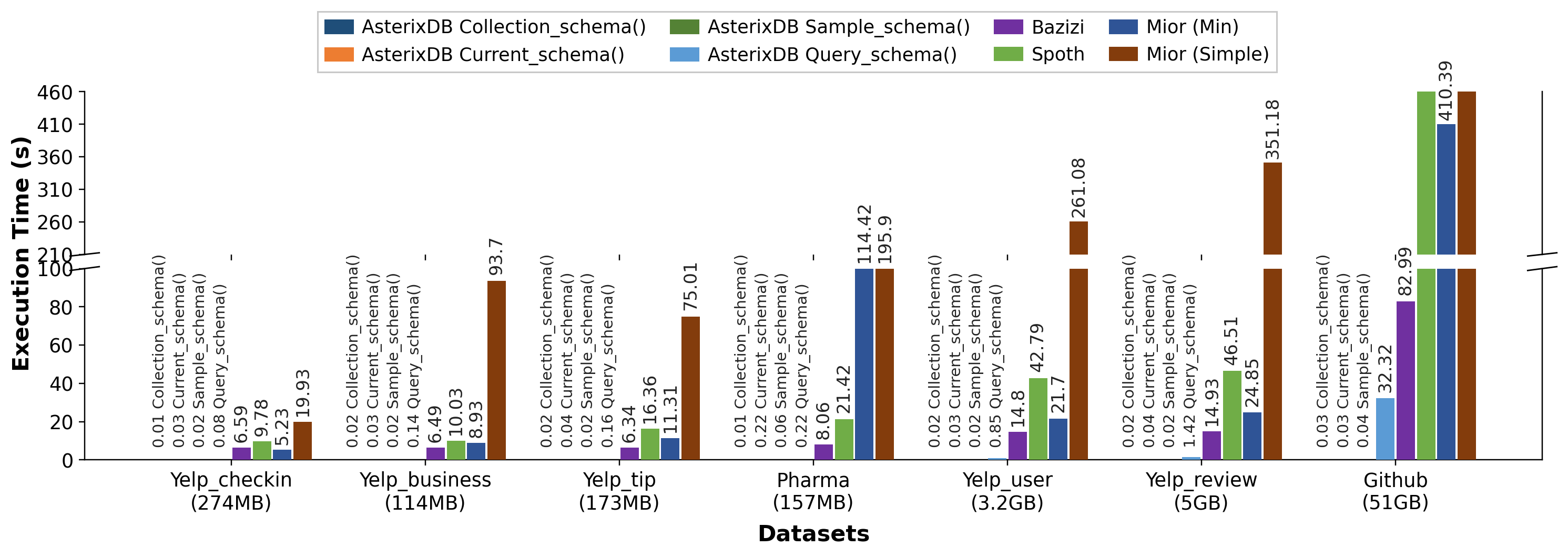}
    \caption{Exp. 4: Schema Inference Runtime (Section \ref{datasets})}
    \label{fig:real-dataset}
    \vspace{-2mm}
\end{figure*}

We assessed the performance of AsterixDB's Query, Collection, Sample, and LSM Schema Inference functions against other schema inference approaches. AsterixDB was configured with 2 NCs and 8 data partitions per NC, while Spark used two worker nodes and HDFS for data storage. Both platforms were fully optimized to utilize 8 CPU cores were allocated 3~GB of JVM heap memory each.

To ensure consistency, the schema inference implementation configurations were mirrored to be as similar as possible between Apache Spark and Apache AsterixDB platforms. The configuration for Apache AsterixDB included 2 Node Controllers (NCs) with 8 partitions per NC. Apache Spark was configured with 2 worker nodes, utilizing Hadoop YARN as the cluster manager. To facilitate data access across worker nodes, we employed Hadoop Distributed File System (HDFS) as the distributed file system for data storage.
The HDFS configuration comprised 2 nodes, co-located on Intel NUC machines with the worker nodes. We utilized Hadoop Disk Balancer to evenly distribute data blocks across the node configuration. To maximize resource utilization, each schema inference implementation was submitted to Apache Spark as a Spark job with a configuration of 8 cores for the executor in the worker node, while Apache AsterixDB's 8 data partitions were selected to fully leverage the available CPU cores and threads of the Intel NUC machines.

Our method was compared against Spark-based implementations by Baazizi \cite{Baazizi2017}, Spoth \cite{Spoth2021}, and Mior's ``Min'' and ``Simple'' modes \cite{Mior2023} (excluding the ``All'' mode due to configuration limits).

The results showed significant differences in execution time. Baazizi's method, which parses JSON character by character, was slower than AsterixDB's native processing. Mior's ``Min'' mode performed similarly to Baazizi's, while Spoth's method was slower due to the bi-clustering algorithm. ``Simple'' mode took the longest time across all datasets due to expensive Monoid calculations, as illustrated in Fig. \ref{fig:real-dataset}.

Execution times increased with dataset size and complexity. The Pharma dataset, with its large number of nodes and keys per record, required longer processing times despite having fewer records. Query Schema Inference was consistently faster while using an algorithmic style similar to Baazizi's and Mior's (\mbox{``Min''}), outperforming Mior by two orders of magnitude on Pharma and Baazizi by an order of magnitude on the Yelp Checkin dataset. Collection, Sample, and LSM Schema Inference consistently completed in 0.03--0.07\,seconds across all datasets. This performance was achieved by deriving schemas directly from metadata, using a constant sample size, and operating over a negligible number of components relative to the total number of records, thereby eliminating the need for record-level scanning.

\subsection{Results and Findings}

The Schema Inference Correctness experiments proved we created valid JSON Schema as per specification. For the record validation the only exception to the perfect recall was due to the sampled data not capturing the keys with nullable values which only represented 0.0007 percent of the dataset. 

The Speed-Up and Scale-Up experiments highlighted our Query Schema Inference's ability to scale efficiently within and across NCs, taking full advantage of Apache AsterixDB's parallel architecture.

AsterixDB's schema inference outperformed the other methods by using the ADM format \cite{AsterixDBDataModel}, which avoids the costly parsing Spark-based implementations require, and by reusing existing dataset metadata, whether from user-defined schema declarations, ANALYZE-generated samples, or LSM component schemas from columnar compaction, rather than computing schemas from scratch. All four schema inference functions achieved strong performance, correctness, and their JSON Schema output equips end users with tools for a range of data exploration use cases.

Spoth's bi-clustering approach, which targets multi-entity detection to reduce ambiguity in optional fields, and Mior's Monoid-based method, which extracts structural and statistical metadata from the dataset, each offer distinct benefits. However, both incur additional overhead. Their design goals prioritize schema succinctness and richer metadata over execution speed, and this is compounded by their reliance on Spark pipelines and pre-processing steps such as requiring newline-delimited JSON or additional work for JSON Schema generation. Our approach, by contrast, prioritizes execution speed, usability, and flexibility by running natively within the DBMS, avoiding both tradeoffs entirely.

\section{Conclusion and Future Work}\label{conclusion}

This paper introduced native, in-engine schema inference functions for Apache AsterixDB that leverage parallel query processing and metadata to make evolving semi-structured schemas directly queryable. Experiments show at least two orders of magnitude speedup over representative Spark-based approaches by avoiding data movement and external analytics jobs. Future work includes assessing schema quality (e.g., succinctness) and enriching inferred schemas with attribute-level statistics such as min/max values and null percentages.

\section*{Acknowledgment}
This work was supported in part by the U.S. National Science Foundation under Grant CNS-2451771 and by the Federal Ministry for Innovation, Mobility and Infrastructure (BMIMI), the Federal Ministry for Economy, Energy and Tourism (BMWET), and the State of Upper Austria in the frame of the SCCH competence center INTEGRATE (FFG grant no. 892418) in the COMET - Competence Centers for Excellent Technologies Programme managed by Austrian Research Promotion Agency FFG.

{\scriptsize
\bibliographystyle{IEEEtran}
\bibliography{sample}
}

\end{document}